\documentclass[11pt]{article}

\usepackage[preprint]{acl}
\usepackage{times}
\usepackage{latexsym}
\usepackage[T1]{fontenc}
\usepackage{microtype}
\usepackage{graphicx}
\title{DocsQA: A Benchmark for Documentation Retrieval\\and Answer Coverage in Developer Support}
\author{%
  \begin{tabular}{@{}c@{\hspace{1.6em}}c@{\hspace{1.6em}}c@{}}
    Fangze Xu\textsuperscript{1} &
    Yukai Song\textsuperscript{2} &
    Siqi Qi\textsuperscript{1}\\[1pt]
    {\normalfont\small\texttt{fzgundam98@gmail.com}} &
    {\normalfont\small\texttt{yus190@pitt.edu}} &
    {\normalfont\small\texttt{cman99747@gmail.com}}
  \end{tabular}\\[5pt]
  {\normalfont\normalsize\textsuperscript{1}\,Independent Researchers}\\
  {\normalfont\normalsize\textsuperscript{2}\,Department of Electrical and Computer Engineering, University of Pittsburgh}}
\hypersetup{
  pdftitle={DocsQA: A Benchmark for Documentation Retrieval and Answer Coverage in Developer Support},
  pdfauthor={Fangze Xu, Yukai Song, Siqi Qi},
  pdfkeywords={information retrieval, developer support, question answering, evaluation}
}

\begin{document}
\raggedbottom
\maketitle

\begin{abstract}
Developer-support agents must find product documentation and explain the conditions and steps needed to resolve a question. Retrieving a relevant page alone tells us little about which steps the answer covers or how many tokens the agent used. We introduce DocsQA, a benchmark linking 467 real questions from GitHub Discussions to 4,860 documentation pages across four software products, 601 normalized question--page labels, and 1,926 model-generated answer requirements. We evaluate five static retrievers in two search settings and compare three agents over 1,401 episodes with a shared generation model. On this development pool, the two agents with indexed search used 59.0--60.5\% fewer runtime tokens than the filesystem agent. Mean weighted answer coverage ranged from 71.1\% to 72.2\%. All paired 95\% intervals for coverage differences included zero. Across three reviews of the same 50 documentation packages, 111 of 150 judgments (74.0\%) rated the supplied pages sufficient to answer the question. These results illustrate why it is useful to measure page recovery, answer coverage, and token usage separately.
\end{abstract}

\begin{figure*}[t]
\centering
\includegraphics[width=\textwidth]{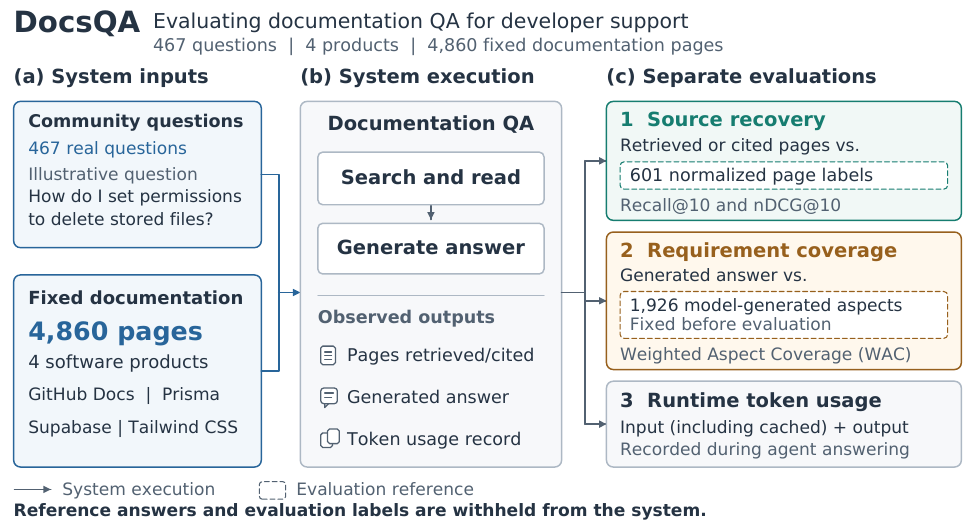}
\caption{DocsQA separates agent inputs from evaluation data. The evaluator compares retrieved pages or final citations with normalized page labels, scores answers against fixed requirements, and records token usage. The permission question illustrates the task.}
\label{fig:docsqa_overview}
\end{figure*}

\section{Introduction}
\label{sec:introduction}

A developer trying to delete stored files needs to know which permissions apply and how to set them. These details may be distributed across documentation pages. Language model agents can search and read such documentation, but a useful support system must turn the retrieved information into an answer that covers the developer's requirements. The number of tokens used to find and explain the answer also matters.

Even a page cited in an accepted answer may omit an essential condition. An agent can also read a page that covers every condition and still skip a necessary step in its answer. Additional searches and reads consume tokens without necessarily improving coverage. Building on technical QA and aspect-aware retrieval benchmarks \citep{castelli-etal-2020-techqa,zhao-etal-2026-rethinking}, we evaluate all three outcomes on the same developer questions.

We introduce \textbf{DocsQA}, comprising 467 community questions over 4,860 fixed pages from GitHub Docs, Prisma, Supabase, and Tailwind CSS. For each question, DocsQA derives page labels from links in the accepted answer and constructs answer requirements from a normalized reference and its evidence (Figure~\ref{fig:docsqa_overview}). Systems search the corresponding product corpus. A separate audit examines whether the supplied pages contain the information needed for a complete answer.

Our experiments demonstrate why these distinctions matter. Across three agent configurations, indexed search uses 59.0--60.5\% fewer tokens than filesystem search, while paired comparisons do not establish an overall coverage advantage. Filesystem search has the highest recall of labeled pages in final citations. The Neo4j-capable agent has the highest observed answer coverage. In three assessments of the same 50 packages, the supplied pages were judged sufficient 74.0\% of the time.

DocsQA makes two contributions.
\begin{enumerate}
\item \textbf{A benchmark for real developer support.} Each question pairs a searchable product corpus with page labels and a weighted set of requirements for evaluating generated answers.
\item \textbf{An analysis of documentation-tool utility.} We compare retrieval, answer coverage, and token usage within a common setting, and audit documentation sufficiency to explain why retrieving known sources alone does not establish a complete answer.
\end{enumerate}

\section{Related Work}
\label{sec:related_work}

\paragraph{Technical QA.}
TechQA collects real IBM support questions but evaluates answer-span extraction over 50 supplied candidate documents per question \citep{castelli-etal-2020-techqa}. TechQA-RAG-Eval adapts this resource for RAG \citep{nvidia2025techqarag}. mtRAG uses human-authored multi-turn conversations over four corpora, including technical documentation \citep{katsis-etal-2025-mt}. BRIGHT-Pro connects static and agentic retrieval to aspect-level answer evaluation across knowledge domains \citep{zhao-etal-2026-rethinking}. DocsQA specializes this joint evaluation for existing developer-support questions over fixed software-product corpora, with traceable historical citations and fixed answer requirements.

\paragraph{Answer evaluation and resource use.}
RAGAS and ARES assess relevance and faithfulness \citep{es-etal-2024-ragas,saad-falcon-etal-2024-ares}, while ALCE evaluates correctness and citation quality \citep{gao-etal-2023-enabling}. A supported answer can still omit a required condition or step. DocsQA explicitly scores requirement coverage and separately audits documentation sufficiency. Complementing RAG configuration studies \citep{wang-etal-2024-searching}, it records runtime token usage alongside these outcomes for agents sharing a generation model and corpus.

\section{DocsQA}
\label{sec:benchmark}

\subsection{Questions and Fixed Documentation}

We collect public GitHub Discussions with accepted answers that link to product documentation. We retain the questions and source links, map the links to fixed documentation snapshots, and normalize the reference answers. The resulting resource contains 467 questions and 4,860 pages (Appendix~\ref{app:data}).

Normalization creates standalone reference answers with claims tied to local evidence, retaining cases that pass coverage and separately worded falsification grades above 0.90. Question images are transcribed once into text shared by all systems. These automated construction checks use the combined reference package. The audit separately tests whether the supplied pages suffice.

Given a question, a system searches the full documentation corpus of the corresponding product and generates an answer covering the applicable conditions and operational steps. All configurations access the same snapshots. Reference answers, page labels, and answer requirements are withheld from systems.

\subsection{Source Recovery and Requirement Coverage}

Historical links map to 527 distinct question--page pairs. Normalization can add successor pages for moved topics and replace empty indexes with content pages. This produces 601 question--page labels for scoring. Recall@10 measures the fraction of a question's labeled pages recovered among the first ten distinct pages. nDCG@10 also accounts for their ranks. Other pages may also support the answer.

We use Luna (\texttt{gpt-5.6-luna}) to construct 1,926 answer aspects from normalized questions, reference answers, and local evidence. Each aspect specifies an expected condition, fact, or step. Descriptions, importance weights, and reference evidence remain fixed across configurations. Following BRIGHT-Pro \citep{zhao-etal-2026-rethinking}, we compute Weighted Aspect Coverage (WAC) for question $q$ as
\begin{equation}
\mathrm{WAC}(q)=
\frac{\sum_{i\in A_q} w_i c_i}{\sum_{i\in A_q} w_i},
\label{eq:wac}
\end{equation}
where $w_i$ is the fixed aspect weight and $c_i$ is 1 for full, 0.5 for partial, and 0 for missing or incorrect coverage. Every fixed aspect enters the denominator. An answer can cover a requirement even when the agent cites a different page.

\subsection{Documentation Sufficiency}

We analyze three sets of binary judgments on the same 50 documentation
packages. Twenty questions have one labeled page and 30 have multiple
labeled pages. A package is sufficient if its documents, allowing
reasonable inference from the question and documentation, support all
essential answer requirements. An essential missing fact, condition,
or implementation detail yields an insufficient judgment. Reference
answers cannot fill evidence gaps. Each review covers all 50 cases.
We report the mean fraction of sufficient judgments across reviews.
The evaluation unit is the supplied package rather than the full
product corpus.

\section{Experiments}
\label{sec:experiments}

\subsection{Setup}
\label{sec:setup}

\paragraph{Configurations.}
We test BM25, Dense, their reciprocal rank fusion (Hybrid), Hybrid with reranking, and Hybrid with native link expansion. Each returns ten distinct pages. Evaluating all five retrievers on 467 questions in two scopes (one product or all four) yields 4,670 rankings. Appendix~\ref{app:retrieval} gives the settings.

All three agents use Luna, the same question order, the same non-retrieval settings, and a common answer schema. \textbf{Filesystem} searches and reads local files. \textbf{Hybrid} uses indexed BM25 and dense retrieval followed by document reads. \textbf{Neo4j-capable} adds conditional graph expansion to Hybrid. All search within the question's product. Each configuration runs once per question, yielding 1,401 first-pass episodes, including failures.

\paragraph{Evaluation.}
We score the top ten pages for each retriever. For agents we score up to ten distinct resolved pages in final citation order. A Luna judge evaluates the three answers jointly as anonymous candidates using complete answers, selected document text, and frozen reference evidence. It assigns aspect labels. A scoring script computes WAC. Invalid trajectories receive zero WAC. Aspect construction, generation, and judging use the same model family.

We average source scores and WAC over questions. For WAC differences, we report descriptive 95\% intervals from 10,000 paired bootstrap resamples of questions. Runtime tokens include generation input (including cached input) and output, excluding offline index construction, graph ingestion, and judging. The question pool was inspected during development and has no held-out split. Appendix~\ref{app:agents} details trajectory and judging rules.

\subsection{Results}
\label{sec:results}

\begin{table}[t]
\centering
\begin{tabular}{@{}lrr@{}}
\hline
Retriever & Recall@10 & nDCG@10 \\
\hline
BM25                  & 46.60 & 0.2913 \\
Dense                 & \textbf{62.94} & \textbf{0.4044} \\
Hybrid                & 60.45 & 0.3822 \\
Hybrid + reranker     & 49.71 & 0.2998 \\
Hybrid + native links & 62.18 & 0.3918 \\
\hline
\end{tabular}
\caption{Product-scoped static retrieval. Scores are macro-averaged over 467 questions. Recall@10 is a percentage.}
\label{tab:retrieval_results}
\end{table}

\paragraph{Page recovery and answer coverage.}
Dense exceeds BM25 by 16.34 percentage points (pp) in Recall@10 (Table~\ref{tab:retrieval_results}). Hybrid gains 1.73~pp with native links and loses 10.74~pp with reranking.

Among agents, Filesystem has the highest final-citation Recall@10, while Neo4j-capable has the highest observed WAC (Table~\ref{tab:agent_results}). For Prisma, Hybrid attains 14.40\% citation recall and 78.70\% WAC. An agent can therefore score well on coverage while citing few of the labeled pages.

\begin{table}[t]
\centering
\begin{tabular}{@{}lrrr@{}}
\hline
Agent & WAC & Recall@10 & Tokens \\
\hline
Filesystem    & 71.49 & \textbf{54.58} & 33,394 \\
Hybrid        & 71.07 & 47.25 & \textbf{13,192} \\
Neo4j-capable & \textbf{72.19} & 50.86 & 13,686 \\
\hline
\end{tabular}
\caption{Agent results over 467 questions per configuration. WAC and final-citation Recall@10 are percentages. Tokens are mean generation tokens per question.}
\label{tab:agent_results}
\end{table}

\paragraph{Indexed search reduces observed token usage.}
Hybrid uses 13,192 tokens per question against Filesystem's 33,394, a 60.5\% reduction. Neo4j-capable uses 13,686, a 59.0\% reduction. WAC spans 71.07--72.19\%. Hybrid minus Filesystem is $-0.42$ pp (95\% interval $[-2.44,+1.62]$). Neo4j-capable minus Filesystem is $+0.70$ pp ($[-1.35,+2.80]$). Both intervals include zero.

Graph expansion occurs in only 2 of 467 Neo4j-capable episodes, both for Prisma. This comparison cannot isolate the effect of graph expansion (Appendix~\ref{app:diagnostics}).

\paragraph{Recovered documentation may omit essential information.}
The three reviews judge 40, 32, and 39 of the same 50 packages
sufficient, yielding a mean sufficiency rate of 74.0\%
(64--80\% across records) and a mean insufficiency rate of 26.0\%.
All three judge the Supabase \texttt{storage.remove()} case
insufficient. The supplied Storage overview mentions custom policies
but omits the required DELETE-policy conditions and configuration
details. The rates describe only these packages (Appendix~\ref{app:audit}).

\section{Conclusion}
\label{sec:conclusion}

DocsQA evaluates how well systems find labeled pages and cover the requirements of real support questions. The filesystem agent had the highest mean recall for final citations. Both indexed agents used fewer tokens, with no clear difference in answer coverage. Even a relevant page can omit an essential step.

\section*{Limitations}

The experiments use a question pool inspected during benchmark development, one generation model, and one run per question and configuration. Generalization to new questions, products, or models remains untested. Page labels are sparse, and the use of question terms to select descendants of empty indexes can favor lexical matches. Aspect construction, generation, and judging use the same model family, introducing possible shared-model bias. The documentation audit covers 50 packages and overrepresents questions with multiple labeled pages. Its three review records have not been jointly adjudicated. It assesses supplied documentation and does not validate the answer aspects or agreement between
automated and human answer scores.

Graph expansion occurs in only two episodes, limiting assessment of its contribution. The experiments do not include a budget-matched fixed-RAG answering control and cannot isolate causal effects of retrieval architecture from the complete configurations. Reported tokens include cached input and exclude offline index construction, graph ingestion, and judging. They measure runtime token usage rather than monetary savings.

\section*{Data and Code Availability}
The \href{https://github.com/PowderXu/DocsQA}{DocsQA repository} provides evaluation code and aggregate results. The \href{https://github.com/PowderXu/docsqa-data}{data repository} provides questions, references, labels, image transcriptions, and documentation. Appendix~\ref{app:provenance} links to the versioned manifest and experiment record.

\paragraph{Data use.}
Links to public discussions preserve attribution and may identify contributors. The \href{https://github.com/PowderXu/docsqa-data/blob/main/THIRD_PARTY_NOTICES.md}{source notices} describe the provenance of the third-party material.

\section*{Acknowledgments}
OpenAI Codex assisted with manuscript revisions, figure labels, and consistency checks against the released data and aggregate results.

\appendix
\section{Dataset Composition and Construction}
\label{app:data}

Table~\ref{tab:dataset_statistics} gives the product breakdown. The construction pipeline started with 798 candidate GitHub Discussions. Of these, 556 passed structural checks and 467 remained after normalization. The original search history and some early selection decisions are incomplete, so the pool may underrepresent topics or products. The release has no train, validation, or test partitions.

\begin{table}[ht]
\centering
\begin{tabular}{@{}lrrr@{}}
\hline
Product & Questions & Pages & Labels \\
\hline
GitHub Docs  & 197 & 3,208 & 260 \\
Prisma       & 125 &   685 & 179 \\
Supabase     &  52 &   770 & 63 \\
Tailwind CSS &  93 &   197 & 99 \\
\hline
\textbf{Total} & \textbf{467} & \textbf{4,860} & \textbf{601} \\
\hline
\end{tabular}
\caption{DocsQA by product. Labels count normalized question--page pairs used for retrieval scoring.}
\label{tab:dataset_statistics}
\end{table}

The released answers distinguish the original URL mappings (\texttt{original\_qrel\_ids}) from the page labels used for scoring (\texttt{qrel\_ids}). Of the 527 original question--page pairs, 516 remain in the scoring set. The normalizer adds 52 new pairs by matching historical URL fragments or paths to local headings and topics. It replaces 11 empty navigation targets with 33 descendant pages selected using question terms. The two sets differ for 63 questions. The 601 scoring pairs refer to 315 distinct pages. Of the 467 questions, 366 have one labeled page and 101 have more than one.

The 1,926 model-generated aspects describe expected conditions, facts, configuration requirements, or operational steps. Each aspect receives an importance rating from 1 to 5. Its weight is the rating divided by the sum of ratings for that question. Descriptions, weights, and evidence mappings remain fixed across configurations. Agents cannot access the reference answers, page labels, or aspects.

Reference normalization combines the question, frozen accepted-answer text, locally resolved documentation sections, historical link fragments, and literal text extracted from reproducible images. It creates a standalone answer with material claims mapped to evidence IDs. Acceptance requires coverage and separately worded falsification grades strictly above 0.90, full coverage of critical requirements, valid evidence citations, and no unsupported or contradictory material claims. The normalizer allows up to two revisions of the initial draft. These construction scores filter reference packages and are distinct from agent WAC.

Question-image transcriptions are supplied identically to all systems. Retrieval uses text only. Aspect labels are prepared offline with Luna from normalized questions, reference answers, requirements, claims, and local evidence. Structural checks validate IDs, weights, and evidence mappings, while semantic correctness and completeness have not been independently verified by domain experts.

\section{Static Retrieval Settings}
\label{app:retrieval}

Dense uses \texttt{all-MiniLM-L6-v2}. The reranker uses \texttt{ms-marco-MiniLM-L-6-v2}. BM25 and Dense each retrieve up to 50 text chunks. Chunks are collapsed into page rankings using the highest-scoring chunk per page. Hybrid combines page rankings through reciprocal rank fusion (RRF) with rank constant 60. Reranking processes up to 45 Hybrid candidate pages. Native-link expansion follows existing documentation links from Hybrid candidates to discover related pages. The corpus produces 31,608 chunks. Native-link expansion uses five seeds, at most two hops, ten neighbors per seed, up to 50 discovered candidates, hop decay 0.5, and expansion weight 0.25. Each method returns ten distinct pages.

The primary setting restricts retrieval to the question's product. Dense retrieval uses exact cosine scoring within the allowed chunks, while BM25 retains corpus-level statistics. Supplementary four-product search uses the full corpus and an HNSW dense index. The scope comparison consequently also contains an implementation difference and is not an isolated estimate of the effect of scope. Five configurations, two scopes, and 467 questions yield 4,670 evaluations.

Recall@10 divides the number of labeled pages in the first ten distinct results by the number of labeled pages for that question. nDCG@10 also rewards higher ranks. Both metrics are macro-averaged over questions. Unlabeled pages receive no gain even when they support the answer.

\section{Agent Execution and Answer Evaluation}
\label{app:agents}

All three configurations use \texttt{gpt-5.6-luna}, the same question order, non-retrieval tool configuration, and final-answer contract. Filesystem accesses local documentation through file search and read tools. Hybrid uses BM25 and dense retrieval combined by RRF, followed by evidence reads. Neo4j-capable adds conditionally available graph expansion to Hybrid. Its graph snapshot contains native documentation links and an existing KGGen artifact. The agent expansion uses five Hybrid seeds, at most two hops, entity degree at most 20, ten graph candidates per seed, and 50 candidates overall.

The configurations run sequentially, once per question, retaining first-pass outputs. Trajectory checks require a successful search-to-read evidence path, resolvable sources, compliance with the corresponding product scope, and a valid final-answer schema. The 6 Filesystem, 5 Hybrid, and 5 Neo4j-capable invalid trajectories remain in the denominators and receive zero WAC. Secondary answer diagnostics retain the judge's values.

Agent source recovery is computed from final ordered citations, capped at ten distinct resolved pages. Other documents encountered during search or reading are retained as trajectory diagnostics and do not enter final-citation recovery. Tool activity, graph expansion, tool-call counts, and end-to-end latency are recorded per question.

The Luna judge assesses the three answers jointly as anonymous candidates. It receives complete answers, full text for the first ten distinct candidate source IDs that resolve in the corpus, and frozen reference evidence. Input truncation is disabled and the local prompt-byte limit is disabled for the reported run. Judgments use medium reasoning, streaming, and a uniform 16,384-token output budget. Incomplete or malformed responses receive no score. It assigns full, partial, or missing/incorrect coverage to every fixed aspect, without adding aspects or changing weights. Deterministic code computes WAC using scores of 1, 0.5, and 0, respectively, and all fixed aspects remain in the denominator. The judge also flags answers containing material unsupported claims or contradictions.

Scores are macro-averaged over all 467 questions. Descriptive 95\% WAC intervals use 10,000 question-wise paired bootstrap resamples (seed 20260831). These intervals describe variation across questions in one run per configuration. Runtime generation tokens count input (including cached input) and output once each. They exclude offline indexing, graph ingestion, and answer judging.

\section{Supplementary Results and Diagnostics}
\label{app:diagnostics}

\subsection{Four-Product Retrieval Scope}

Table~\ref{tab:full_scope} reports supplementary source recovery when all four products can be searched. The ranking matches the primary setting, with Dense first and BM25 last.

\begin{table}[ht]
\centering
\begin{tabular}{@{}lrr@{}}
\hline
Retriever & Recall@10 & nDCG@10 \\
\hline
BM25                  & 43.79 & 0.2693 \\
Dense                 & \textbf{61.33} & \textbf{0.3957} \\
Hybrid                & 58.42 & 0.3719 \\
Hybrid + reranker     & 48.92 & 0.2947 \\
Hybrid + native links & 60.68 & 0.3806 \\
\hline
\end{tabular}
\caption{Four-product search, macro-averaged over 467 questions. Recall@10 is a percentage.}
\label{tab:full_scope}
\end{table}

\subsection{Paired Coverage and Statement Reliability}

Table~\ref{tab:paired} includes all three paired WAC contrasts. Every interval includes zero. The intervals are compatible with both gains and losses in coverage. They do not establish equivalence.

\begin{table}[ht]
\centering
\begin{tabular}{@{}lrr@{}}
\hline
Contrast & $\Delta$WAC & 95\% interval \\
\hline
Hybrid $-$ Filesystem & $-0.42$ & $[-2.44,+1.62]$ \\
Neo4j $-$ Filesystem  & $+0.70$ & $[-1.35,+2.80]$ \\
Neo4j $-$ Hybrid      & $+1.12$ & $[-0.54,+2.77]$ \\
\hline
\end{tabular}
\caption{Question-wise paired WAC differences in percentage points. Neo4j abbreviates Neo4j-capable.}
\label{tab:paired}
\end{table}

The proportions of answers judged to contain material unsupported claims or contradictions are 23.77\%, 25.05\%, and 24.63\% for Filesystem, Hybrid, and Neo4j-capable, respectively. These diagnostics concern statement reliability and complement coverage. For the Prisma subset, Hybrid's final-citation Recall@10 is 14.40\% while WAC is 78.70\%, illustrating the distinction between recovering labeled pages and covering fixed requirements.

Graph expansion is recorded in only 2 of 467 Neo4j-capable episodes, both for Prisma. Aggregate arm comparisons do not establish the benefit of graph expansion itself.

\subsection{A Separate Historical Candidate Diagnostic}

An earlier run with separate product indexes measures whether labeled question--page pairs enter the candidate pool and survive into the final ranking. Native-link expansion increases the number of labeled pairs in the candidate pool from 454 to 493, while final top-ten recovery remains 329 before and after expansion. These figures come from an earlier setup. We report them separately from Table~\ref{tab:retrieval_results}.

\subsection{Product-Level Results}

Tables~\ref{tab:retrieval_product} and~\ref{tab:agent_product} retain the complete product breakdown for the primary metrics. All product groups use the same frozen questions and pages. Corpus size, question types, and content vary together across products, so these results do not isolate the cause of the differences.

\begin{table*}[!t]
\centering
\begin{tabular*}{\textwidth}{@{\extracolsep{\fill}}llrr@{}}
\hline
Product & Retriever & Recall@10 & nDCG@10 \\
\hline
GitHub Docs & BM25 & 44.32 & 0.2794 \\
GitHub Docs & Dense & 60.88 & 0.4107 \\
GitHub Docs & Hybrid & 58.53 & 0.3984 \\
GitHub Docs & Hybrid + reranker & 48.63 & 0.3124 \\
GitHub Docs & Hybrid + links & 62.13 & 0.4233 \\
\hline
Prisma & BM25 & 25.87 & 0.1540 \\
Prisma & Dense & 46.40 & 0.2719 \\
Prisma & Hybrid & 40.80 & 0.2255 \\
Prisma & Hybrid + reranker & 27.47 & 0.1449 \\
Prisma & Hybrid + links & 39.60 & 0.2255 \\
\hline
Supabase & BM25 & 41.35 & 0.2606 \\
Supabase & Dense & 56.73 & 0.3699 \\
Supabase & Hybrid & 56.73 & 0.3455 \\
Supabase & Hybrid + reranker & 52.88 & 0.2890 \\
Supabase & Hybrid + links & 59.62 & 0.3428 \\
\hline
Tailwind CSS & BM25 & 82.26 & 0.5183 \\
Tailwind CSS & Dense & 93.01 & 0.5887 \\
Tailwind CSS & Hybrid & 93.01 & 0.5788 \\
Tailwind CSS & Hybrid + reranker & 80.11 & 0.4873 \\
Tailwind CSS & Hybrid + links & 94.09 & 0.5761 \\
\hline
\end{tabular*}
\caption{Product-level static retrieval in the primary product-scoped setting. Recall@10 is a percentage. Native-link expansion is abbreviated as Hybrid + links.}
\label{tab:retrieval_product}
\end{table*}

\begin{table*}[!t]
\centering
\begin{tabular*}{\textwidth}{@{\extracolsep{\fill}}llrrrrr@{}}
\hline
Product & Agent & WAC & Recall@10 & nDCG@10 & Tokens & Invalid \\
\hline
GitHub Docs & Filesystem & 67.79 & 52.56 & 0.4760 & 32,814 & 1/197 \\
GitHub Docs & Hybrid & 67.33 & 50.60 & 0.4593 & 12,352 & 3/197 \\
GitHub Docs & Neo4j & 70.46 & 57.29 & 0.4954 & 11,766 & 0/197 \\
\hline
Prisma & Filesystem & 75.66 & 24.67 & 0.2327 & 39,901 & 4/125 \\
Prisma & Hybrid & 78.70 & 14.40 & 0.1388 & 14,303 & 1/125 \\
Prisma & Neo4j & 75.80 & 15.33 & 0.1418 & 15,109 & 4/125 \\
\hline
Supabase & Filesystem & 67.85 & 75.96 & 0.6751 & 31,385 & 1/52 \\
Supabase & Hybrid & 65.01 & 58.65 & 0.5454 & 11,419 & 1/52 \\
Supabase & Neo4j & 68.41 & 62.50 & 0.5286 & 12,105 & 1/52 \\
\hline
Tailwind CSS & Filesystem & 75.75 & 87.10 & 0.7842 & 26,997 & 0/93 \\
Tailwind CSS & Hybrid & 72.14 & 77.96 & 0.6833 & 14,470 & 0/93 \\
Tailwind CSS & Neo4j & 73.11 & 78.49 & 0.6794 & 16,724 & 0/93 \\
\hline
\end{tabular*}
\caption{Product-level agent results. WAC and final-citation Recall@10 are percentages. Tokens are mean generation tokens per question. Invalid trajectories remain in the denominators. Neo4j abbreviates Neo4j-capable.}
\label{tab:agent_product}
\end{table*}

\section{Documentation-Sufficiency Audit Protocol}
\label{app:audit}

The three reviews cover the same 50 packages, which span 81 distinct pages. Using normalized labels, 20 questions have one page and 30 have several. Using the original URL mappings, only 17 of these 50 questions have multiple pages. The sampling procedure allocates cases by product within each normalized label stratum and ranks question IDs by a seeded hash (seed 20260907). Each record answers the question
\emph{Do the provided documents, taken together, contain enough
information to answer all essential parts of the question?}

A \textbf{Yes} judgment requires sufficient documentary support for
all essential requirements, allowing reasonable inference from the
question and supplied documentation. A \textbf{No} judgment indicates
an essential missing fact, condition, or implementation detail.
The audit concerns supplied documentation rather than reference-answer
correctness or generated-answer quality.

\begin{table}[!htbp]
\centering
\begin{tabular}{@{}lrrr@{}}
\hline
Review & Yes & No & Sufficiency \\
\hline
Review 1 & 40 & 10 & 80.0\% \\
Review 2 & 32 & 18 & 64.0\% \\
Review 3 & 39 & 11 & 78.0\% \\
\hline
Mean & --- & --- & 74.0\% \\
\hline
\end{tabular}
\caption{Documentation-sufficiency judgments for the same 50 cases.
The mean averages the three review-level sufficiency rates.}
\label{tab:human_review}
\end{table}

The 150 ratings include 111 Yes (74.0\%) and 39 No (26.0\%) judgments (Table~\ref{tab:human_review}). Majority voting yields Yes on 38 of 50 cases (76.0\%).
The records agree on 37 cases (30 Yes and seven No) and split on 13.

Review 1 records labels only. Review 2 contains conversation-assisted first-pass judgments with reasons for every case. Review 3 gives reasons for its No judgments. The records have not been jointly adjudicated.

The \href{https://github.com/PowderXu/docsqa-data/tree/main/human_review_50}{public review materials} supply the cases and blank forms. Their four response options differ from the binary summaries reported here.

All three records mark the Supabase file deletion example (case 26) as No.
Its supplied Storage overview omits the DELETE-policy requirements
and configuration details needed to resolve the question.
This example demonstrates an evidence gap within the supplied package.

The reported rates describe these 50 packages, rather than
answerability over the full product corpora. The audit does not
validate the model-generated aspect inventory or agreement between
automated and human answer scores.
\section{Additional Related Work}
\label{app:additional_related}

BEIR benchmarks lexical and neural retrievers across heterogeneous tasks and domains \citep{thakur2021beir}. DocsQA complements such retrieval evaluation by measuring whether generated developer-support answers cover fixed requirements and by recording resource use for the same questions.

ReAct interleaves reasoning with actions that gather information from external sources \citep{yao2023react}. In DocsQA, agents search, read, and sometimes expand their evidence before answering. Our comparisons evaluate complete tool configurations with a shared generation model and corpus.

\newpage
\section{Experiment Provenance}
\label{app:provenance}

The static retrieval runs took place on September 21, 2026, and agent generation and judging on September 21--22. The \href{https://github.com/PowderXu/docsqa-data/blob/19af578bead6c8317d29598c409e982886951cbe/data/manifest.json}{data manifest at revision \texttt{19af578}} records the file hashes and source snapshots. Dense and reranker revisions begin \texttt{1110a243} and \texttt{233902d2}, respectively. All systems use the same documentation snapshots, questions, and frozen aspect inventory. We ran the agents sequentially with four Torch threads and used four workers for judging.

The \href{https://github.com/PowderXu/DocsQA/blob/0b34cf6481a9fdbd7ba1c2f328267ea8d5a4db8b/docs/RESULTS.md}{experiment record} reports aggregate scores and settings. To fetch the pinned dataset without authentication, use a local copy of the dataset source configuration with \texttt{visibility} set to \texttt{public} and leave the pinned revision and manifest hash unchanged.

The agent run contains only first-pass answers. The final structured-output judge requires exactly three candidates and the unchanged aspect IDs and counts. The final evaluation excludes earlier diagnostic judgments. It reuses eight technical pilot judgments obtained under the same final settings. Generation tokens reported in the paper exclude judge usage and offline construction.

Recorded p50/p95 agent latencies in seconds are 9.53/16.03 for Filesystem, 10.22/15.21 for Hybrid, and 9.41/14.37 for Neo4j-capable. Mean tool calls per question are 8.21, 5.67, and 5.04, respectively. Latency depends on the execution environment.

\end{document}